\documentclass[letterpaper,twocolumn,10pt]{article}
\pdfoutput=1
\PassOptionsToPackage{table}{xcolor}
\PassOptionsToPackage{hyphens}{url}
\usepackage{usenix-2020-09}

\usepackage{amsmath,amssymb,amsfonts}
\usepackage{booktabs,tabularx,array,multirow}
\usepackage{graphicx,xspace,caption}
\usepackage{enumitem}
\usepackage{etoolbox}
\usepackage{stfloats}
\IfFileExists{xurl.sty}{\usepackage{xurl}}{}

\makeatletter
\patchcmd{\@maketitle}{\vbox to 2.5in}{\vbox to 2.80in}{}{}
\patchcmd{\@maketitle}{\vskip 0.375in minus 0.300in}{\vskip 0.22in minus 0.08in}{}{}
\renewcommand{\section}{\@startsection{section}{1}{\z@}%
  {-2.4ex plus -0.5ex minus -0.2ex}{1.3ex plus 0.2ex}{\reset@font\large\bf}}
\renewcommand{\subsection}{\@startsection{subsection}{2}{\z@}%
  {-1.8ex plus -0.5ex minus -0.2ex}{0.95ex plus 0.2ex}%
  {\normalfont\fontsize{11}{13}\selectfont\bfseries\raggedright}}
\makeatother

\graphicspath{{figures/}{./}}

\newcommand{\sys}{\textsc{IterSim}\xspace}
\newcommand{\us}{$\mu$s\xspace}
\newcommand{\gpuhr}{GPU$\cdot$h\xspace}
\newcommand{\pp}{pp\xspace}
\newcommand{\para}[1]{\smallskip\noindent\textbf{#1.}\hspace{0.4em}}
\definecolor{rowtint}{RGB}{240,247,255}

\setlist[itemize]{leftmargin=1.3em,topsep=2pt,itemsep=1.5pt,parsep=0pt}
\setlist[enumerate]{leftmargin=1.5em,topsep=2pt,itemsep=1.5pt,parsep=0pt}
\renewcommand{\smallskip}{\vspace{2pt}}
\AtBeginDocument{%
  \setlength{\abovedisplayskip}{5pt plus 2pt minus 1pt}%
  \setlength{\belowdisplayskip}{5pt plus 2pt minus 1pt}%
  \setlength{\abovedisplayshortskip}{3pt plus 1pt minus 1pt}%
  \setlength{\belowdisplayshortskip}{3pt plus 1pt minus 1pt}%
}
\hypersetup{pdfauthor={}}

\title{\Large \bf \sys: Rethinking Training Simulation in the Agent Era}
\author{%
{\rm Yanru Li\textsuperscript{1,2,}}\begin{NoHyper}\thanks{Equal contribution.}\end{NoHyper}\hspace{0.35em}\quad
{\rm Ting Sun\textsuperscript{1,}}\footnotemark[1]\hspace{0.35em}\quad
{\rm Xiaojie Huang\textsuperscript{1}}\quad
{\rm Zeyu Li\textsuperscript{1}}\quad
{\rm Junfeng Lin\textsuperscript{2}}\quad
{\rm Zongle Huang\textsuperscript{2}}\\[3pt]
{\rm Xingyi Li\textsuperscript{3}}\quad
{\rm Zhehao Lin\textsuperscript{1}}\quad
{\rm Guangrong He\textsuperscript{1}}\quad
{\rm ChonLam Lao\textsuperscript{2}}\quad
{\rm Mingyu Gao\textsuperscript{2}}\\[8pt]
\textsuperscript{\rm 1}Wizard Intelligence Learning Lab (WILL)\quad
\textsuperscript{\rm 2}Tsinghua University\\[2pt]
\textsuperscript{\rm 3}Beijing University of Posts and Telecommunications\\[8pt]
{\small\normalfont\ttfamily \{liyanru24, linjf21, huangzl23\}@mails.tsinghua.edu.cn}\\[1.5pt]
{\small\normalfont\ttfamily \{sunting, huangxiaojie, ethan, linzhehao, heguangrong\}@wizardquant.com}\\[1.5pt]
{\small\normalfont\ttfamily xingyili@bupt.edu.cn\quad liujl18@tsinghua.org.cn\quad gaomy@tsinghua.edu.cn}
}
\date{}

\begin{document}

\maketitle

\begin{abstract}
In large-scale LLM training, every bit of GPU performance
matters.
Achieving high training performance increasingly requires
labor-intensive optimizations at the kernel level.
Coding agents are beginning to automate this process,
but require frequent and inexpensive performance feedback.
Training simulation can provide such feedback, yet existing
simulators are designed primarily for configuration
exploration rather than the continuous evaluation of
evolving implementations.

We present \sys, a training simulator designed
for agent-driven performance optimization.
\sys evaluates large-scale distributed training
using a single physical GPU by emulating local kernel
interactions, simulating remote GPU behavior, and adaptively
reusing performance measurements across implementation
changes.

Across 35 training configurations on 32--256 H200 GPUs,
\sys achieves mean absolute percentage errors
of 1.75\% in step time and 0.66\% in peak memory, using
$126\times$ fewer GPU-hours than a state-of-the-art
training emulator.
Given a kernel optimization task targeting $1.5\times$
the original training throughput, a coding agent using
\sys reaches the target $7.24\times$ faster
and consumes $155.6\times$ fewer GPU-hours than the same
agent using a state-of-the-art simulator, with a final step-time
prediction error of only $2.7\%$ for the resulting
implementation.
\end{abstract}
\section{Introduction}
\label{sec:intro}

Training large language models (LLMs) demands substantial computational
resources. Alibaba, xAI, and Meta have each deployed clusters with at
least 100K GPUs, with Alibaba's shared production AI cluster exceeding
150K GPUs~\cite{alibaba_trace,xai,meta}. OpenAI used over 100K GPUs
for a single GPT-6 Astra training run~\cite{openai_astra_training}. Even on a
smaller cluster of 2,048 H800 GPUs, pretraining DeepSeek-V3 consumed
2.664 million GPU-hours~\cite{liu2024deepseekv3}. At the 64K-GPU scale
observed in production training~\cite{golden2025prism}, a 1\% increase
in throughput saves over 15K GPU-hours on a workload that would
otherwise take one day.

To squeeze more performance out of these expensive GPUs,
training systems must maximize hardware utilization even
at the level of individual kernels.
For example, megakernels fuse computation and communication
at tile granularity to exploit hardware resources that
would otherwise remain underutilized~\cite{flux,comet,tilelink}.
Similarly, DeepEP facilitates computation--communication
overlap through optimized communication kernels, improving
DeepSeek-V3 training throughput by 32\%~\cite{deepep_torchtitan}. 
Effectively overlapping computation and communication
has thus become essential to achieving high training
performance.
However, developing these optimizations is labor-intensive,
and the optimal implementation varies with hardware,
parallelization strategies, and workloads~\cite{zhao2025deepep,zheng2025tritondistributed}.
Human engineering effort has become a bottleneck in
sustaining high training performance.

Coding agents offer an opportunity to overcome this
bottleneck.
By inspecting execution profiles, modifying kernel
implementations, and iterating on performance feedback,
agents can continuously optimize training systems with
limited human intervention. For example, Meta's KernelEvolve reduces kernel development
time from weeks to hours and achieves over 25\% improvement
in training throughput for a production ads
model~\cite{kernelevolve}. 
However, while agents accelerate implementation development,
evaluating each candidate on a large GPU cluster remains
costly.
\textit{The bottleneck thus shifts from implementation
development to performance evaluation.}

Training simulation~\cite{astrasim3_2026,charon2026,qin2026phantora,xi2026crystalllm,wang2025simai} has traditionally addressed
this problem by enabling developers to explore different
parallelization strategies, scheduling policies, and
hardware configurations without running training on
the full target GPU cluster.
Agent-driven optimization, however, changes the nature
of this exploration: rather than evaluating different
configurations of an existing training system, simulators
must now evaluate a continuously evolving training system.
This poses three challenges for existing simulators.
First, analytical models and isolated operator profiles
cannot capture low-level kernel modifications or their
dynamic interference during concurrent execution.
Second, hardware-assisted emulators capture actual
execution behavior but still require entire communication
groups to remain physically present, limiting hardware
savings and evaluation concurrency across frequent iterations.
Third, continuous code evolution breaks the amortization
assumption of offline profiling: implementation changes
repeatedly invalidate prior measurements, making iterative
reprofiling prohibitively expensive.

We present \sys, a training simulator designed
for continuous, agent-driven performance optimization.
\sys combines hardware-assisted emulation
with simulation to evaluate large-scale training systems
using a single physical GPU.
Its design addresses three key challenges:

\noindent\textbf{High fidelity under implementation
changes~(\S\ref{sec:overlap}).}
Instead of modeling kernels independently, \sys
executes computation and communication together on a
physical GPU.
It virtualizes remote data transfers while preserving
the local resource consumption and execution dependencies
of communication kernels, capturing how implementation
changes affect concurrent execution.

\noindent\textbf{Low-cost evaluation of distributed
execution~(\S\ref{sec:hijack}).}
\sys decouples the local execution of
communication kernels from the progress of remote GPUs.
By reconstructing communication and synchronization
across distributed GPUs from a small number of sampled
rank executions, \sys captures distributed
execution behavior without physically executing entire
communication groups.

\noindent\textbf{Low evaluation cost as implementations
evolve~(\S\ref{sec:credibility}).}
Rather than reprofiling every modified implementation,
\sys models performance at different
granularities, from entire kernels to individual
communication primitives.
It adaptively selects the appropriate granularity based
on the validity of existing measurements and quantifies
prediction uncertainty to determine when additional
profiling is necessary.

We evaluate \sys across 35 training configurations
on clusters of 32--256 H200 GPUs.
Using a single GPU, \sys predicts training step
time and peak GPU memory usage with mean absolute percentage
errors of 1.75\% and 0.66\%, respectively, and correctly
predicts the direction of performance changes in all 13
evaluated overlap pairs.
It reduces GPU-hour consumption by $74.1\times$ compared
to physical cluster execution and $126.1\times$ compared
to CrystalLLM.
We further evaluate \sys in an agent-driven
optimization task.
To achieve $1.5\times$ the original training throughput,
a coding agent using \sys takes $7.24\times$
less time and consumes $155.6\times$ fewer GPU-hours
than the same agent using CrystalLLM.
The predicted step time of the resulting implementation
differs from real-cluster measurements by only 2.7\%.
\section{Background and Motivation}
\label{sec:background}

\addvspace{0.4\baselineskip}
\subsection{The Never-Ending Pursuit of Training Performance}
\label{sec:bg_overlap}

Training large language models (LLMs) can consume millions of GPU-hours,
making even marginal performance improvements economically
significant~\cite{liu2024deepseekv3,golden2025prism}. Achieving high training performance today
requires going beyond operator-level scheduling to co-optimize
computation and communication at the level of kernel
implementations~\cite{flux,tilelink,zheng2025tritondistributed}.

\textbf{Squeezing every bit of performance out of GPUs.}
Even highly optimized kernels leave hardware resources underutilized
when executed sequentially. Overlapping computation and communication
allows these resources to be utilized concurrently~\cite{narayanan2021megatron,liu2024deepseekv3}.
However, overlapping kernels compete for shared hardware resources,
including SMs, shared memory, and HBM bandwidth.
DeepEP~\cite{zhao2025deepep}, for example, exposes the number of SMs allocated
to communication as a tunable parameter. Allocating more SMs may
accelerate communication but slow down concurrent computation,
potentially increasing the overall training step time.

Recent optimizations, such as persistent kernels, megakernels,
and computation--communication fusion~\cite{flux,comet,tilelink,zheng2025tritondistributed}, further push
scheduling and resource allocation decisions into kernel
implementations. For example, interleaving GEMM computation and
communication at tile granularity exposes multiple interdependent
optimization choices, including tile sizes, communication chunk
sizes, CTA allocation, and synchronization placement. These
implementation choices can substantially affect end-to-end
training performance even when operator semantics, tensor shapes,
and communication volumes remain unchanged.

\textbf{Performance optimization is a moving target.}
Even after carefully optimizing a kernel implementation for a
particular training configuration, the same implementation may
no longer be optimal when the hardware, parallelization strategy,
or workload changes.

\begin{figure}[t]
  \centering
  \includegraphics[width=\linewidth]{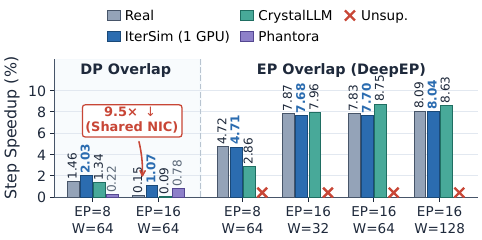}
  \caption{Measured and predicted step-time gains from enabling overlap on
  32--128 H200 GPUs (\texttt{NSA-27B}). In the first two groups ($W=64$),
  the measured gain from DP overlap falls from 1.46\% at EP=8 to 0.15\%
  at EP=16.}
  \label{fig:mot_gains}
\end{figure}

Figure~\ref{fig:mot_gains} illustrates this on a 64-GPU H200
configuration. With intra-node EP=8, enabling data-parallel
communication overlap improves training performance by 1.46\%. With
cross-node EP=16, the same optimization yields only a 0.15\%
improvement, as expert-parallel and data-parallel communication
compete for the same network resources. Simply changing the
parallelization strategy reduces the benefit of the optimization by
more than 9$\times$.

Even within the same training configuration, changes in the
workload can affect the effectiveness of existing optimizations.
In MoE training, for example, variations in token routing change
both the computational load of each expert and the traffic across
network links, potentially rendering previously optimized kernel
implementations or overlap strategies suboptimal.

Achieving high training performance is therefore not a one-time
engineering effort. As training configurations and workloads evolve,
engineers must repeatedly identify bottlenecks, modify implementations,
and evaluate their impact on end-to-end training performance.
The extent to which such optimizations can be pursued has
traditionally been limited by human engineering effort.

Yet, \textit{Agents change the game.}
Coding agents are beginning to automate this traditionally
labor-intensive process~\cite{kernelevolve,ouyang2025kernelbench,chen2026atrain}.
Given a target workload, correctness constraints, and a
performance objective, agents can inspect execution profiles,
modify kernel implementations, and refine them based on
performance feedback with limited human intervention.
Rather than relying on engineers to periodically optimize
training systems, agents open up the possibility of continuously
exploring and refining implementations as training requirements
evolve.
This can improve training efficiency and allow more training
to be performed under the same hardware budget.
Realizing this potential, however, requires performance
evaluation to keep pace with the rate at which agents
generate and refine implementations.

\subsection{Rethinking Simulation in the Agent Era}
\label{sec:bg_agent}

Training simulation~\cite{qin2026phantora,wang2025simai,astrasim3_2026,xi2026crystalllm,charon2026} has long been used to explore the
performance of large-scale training systems without requiring
access to the full target GPU cluster. As agents accelerate
implementation development, simulation becomes even more important:
generating new implementations is increasingly inexpensive, but
evaluating each of them on a large GPU cluster remains costly.
The bottleneck thus shifts from implementation development toward
performance evaluation.

More importantly, agent-driven optimization changes what training
simulators need to support. Rather than evaluating different
configurations of an existing training system, simulators must
now evaluate a continuously evolving training system. This
introduces two challenges.

\textbf{The implementation itself becomes a search variable.}
Agent-driven optimization goes beyond searching for better execution
configurations to modifying the kernel implementations themselves.
As discussed in \S\ref{sec:bg_overlap}, such modifications can
substantially affect end-to-end training performance without
changing operator semantics, tensor shapes, or communication
volumes. Evaluating these optimizations requires capturing not
only changes in individual kernel performance, but also their
impact on concurrent execution.

Existing distributed training simulators, such as ASTRA-sim,
SimAI, and LLMCompass~\cite{astrasim3_2026,wang2025simai,llmcompass}, primarily rely on analytical
models or pre-collected performance profiles to explore execution
configurations, including parallelization strategies, batch sizes,
and hardware configurations. Changes to kernel implementations
are not directly reflected in these models. More recent systems,
such as Phantora~\cite{qin2026phantora}, incorporate actual framework execution
and kernel profiling to obtain performance measurements. However,
even accurate measurements of individual kernels are insufficient
to capture how implementation changes affect resource contention
and computation--communication overlap throughout the training step.

\textbf{Evaluation costs accumulate with every edit.}
As agents generate and refine implementations, performance
evaluation must keep pace with implementation development.
Even a relatively inexpensive evaluation can incur substantial
cumulative costs when repeated across hundreds or thousands of
candidates. Moreover, implementation changes may invalidate
previously collected performance measurements, limiting the extent
to which profiling costs can be amortized across evaluations.

Hardware-assisted emulation, such as CrystalLLM~\cite{xi2026crystalllm}, offers
a promising approach to capturing implementation-level behavior
while reducing the physical hardware requirements of evaluating
large-scale training. However, the remaining hardware cost and
the potential need for repeated profiling and preparation can
still make continuous optimization expensive. Supporting this
process therefore requires reducing not only the hardware cost
of each evaluation, but also the amount of performance information
that must be collected again after each implementation change.

\subsection{Design Goals}
\label{sec:bg_goals}

To make continuous performance optimization practical, we seek
a performance evaluation system that can accurately assess
implementation changes in large-scale training at a cost low
enough to sustain repeated optimization. This leads to three
design goals.

\textbf{High fidelity under kernel interactions~(\S\ref{sec:overlap}).}
The evaluator must accurately capture the impact of implementation
changes on end-to-end training performance. This requires more
than predicting the execution time of individual kernels.
When kernels execute concurrently, a change to one kernel can
alter its resource consumption and consequently the performance
of other kernels. The evaluator must capture these interactions,
including resource contention, computation--communication overlap,
and execution dependencies, even as the underlying kernel
implementations change.

\textbf{Low hardware cost across communication patterns~(\S\ref{sec:hijack}).}
While distributed computation can often be emulated on fewer
GPUs, reducing the hardware required for communication remains
challenging. Communication involves interactions among multiple
GPUs, and reproducing these interactions through physical execution
can require an entire communication group. This becomes particularly
expensive for large communication groups, such as those used in
expert parallelism. The evaluator should decouple its physical
hardware requirements from the size of communication groups,
while accurately capturing communication performance and its
interactions with local computation.

\textbf{Low evaluation cost across implementation changes~(\S\ref{sec:credibility}).}
Continuous optimization should not require collecting a new
set of performance measurements after every implementation
change. Although a kernel modification may invalidate some
existing measurements, much of the previously collected
performance information may still be useful. The evaluator
should identify which measurements remain valid and reuse
them whenever possible. When existing measurements are no
longer sufficient, it should adapt the granularity of performance
modeling to maintain accuracy while minimizing the need for
additional profiling and calibration.

To achieve these goals, we develop \sys{}, a performance
evaluation system that combines hardware-assisted emulation
with simulation. \sys{} captures fine-grained kernel interactions
on a single physical GPU, simulates the behavior of remote GPUs,
and adaptively reuses performance measurements across
implementation changes.
\section{System Overview}
\label{sec:overview}

\begin{figure*}[t]
  \centering
  \includegraphics[width=\textwidth]{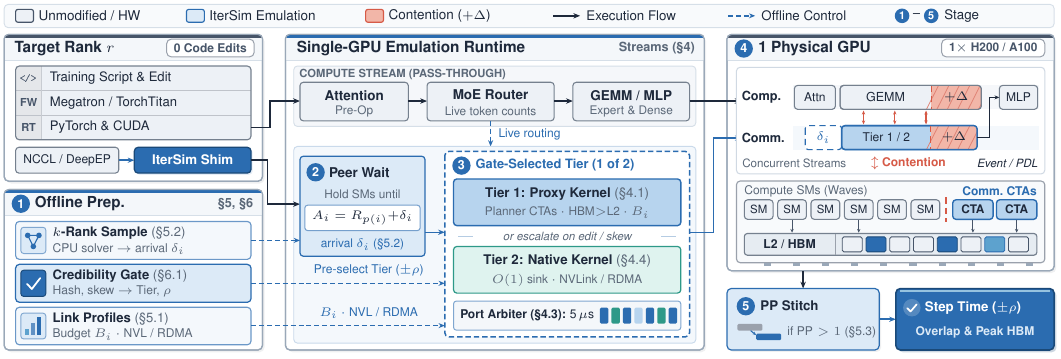}
  \caption{The single-GPU execution boundary. Rank samples supply peer arrivals, and transport measurements supply service budgets or link rates while the selected communication kernel shares the GPU with native compute.}
  \label{fig:arch}
\end{figure*}

\sys estimates how a kernel, schedule, or parallelism edit affects distributed step time and peak HBM on one physical GPU by separating local execution from remote peer progress.
As Figure~\ref{fig:arch} shows, one GPU runs a single rank's unmodified compute kernels alongside local communication work, while timing models supply peer arrival times and remote transfer durations.
We support two execution tiers (\S\ref{sec:overlap}): Tier~1 runs a proxy reproducing launch geometry and HBM traffic over a calibrated service budget, while edits that modify a communication kernel (such as DeepEP chunk size) or leave calibrated profiles escalate to Tier~2 to run the native kernel with intercepted transfers at calibrated link rates.

\para{Offline preparation}
Before GPU execution, a CUDA-free process resolves parallel groups and layer assignment, and the credibility gate checks code fingerprints, topology, and profiles to pick Tier~1 or Tier~2 (\S\ref{sec:credibility}).
When MoE skew or cross-group stragglers stagger arrivals, we trace a small sample of logical ranks and run an offline CPU solver to predict peer arrival intervals (\S\ref{sec:hijack}).

\para{Single-GPU execution}
The unmodified framework submits compute and communication on its original CUDA streams.
The communication kernel waits on-device for modeled peer readiness while holding SM slots, contends for HBM bandwidth during payload movement, and signals native events to release consumers and allocator buffers, using bounded synthetic activations for remote inputs.
For pipeline parallelism, \sys replays each distinct stage sequentially on one GPU and stitches sends and receives into the critical path (\S\ref{sec:ov_pp}).
Finally, the credibility gate compares baseline and candidate runs to decide whether timing evidence resolves a true speedup (\S\ref{sec:paired_decision}).
\section{Single-GPU Communication Emulation}
\label{sec:overlap}

Single-GPU emulation breaks when collectives are modeled as host-side delays.
A host sleep leaves SMs and memory controllers idle during communication, hiding the contention that turns overlap into a slowdown.
Even on-device, shifting a wait from entry to exit changes how payload traffic overlaps concurrent GEMMs.
We therefore keep communication on the framework's original CUDA streams and preserve its resource footprint, payload layout, and dependency edges.
Calibrated kernels run via a Tier-1 proxy, while edited or out-of-profile kernels run natively under Tier-2 transport interception.

\subsection{Decoupling Resource Geometry from Service Time}
\label{sec:ov_intra}

Two collectives with equal duration affect a concurrent GEMM differently if one occupies 8~SMs and another claims 24~SMs with heavy shared memory.
Matching duration alone mispredicts wave quantization, so we decouple launch geometry from network service time.

For each NCCL collective, \sys invokes the upstream NCCL planner with the target placement and message size to obtain Ring or Tree CTA counts, threads per block, and shared memory.
A separate calibrated budget sets service duration once peers arrive (\S\ref{sec:service}).
Launching the proxy with planner geometry lets the GPU scheduler determine remaining SM slots and GEMM wave counts.

The proxy also executes local copies or fills to preserve state for in-place reductions and optimizer buckets.
When a collective launches more CTAs than fit concurrently, a grid-wide entry barrier deadlocks the first wave waiting for a second wave that cannot schedule.
Instead, the first resident CTA records a shared time origin that later waves read upon scheduling.

\subsection{Emulating Calibrated MoE Transfers (Tier~1)}
\label{sec:proxy}

MoE calls like DeepEP dispatch and combine are harder to proxy than dense collectives because their output layout sets downstream grouped-GEMM shapes.
Without routing metadata and live memory traffic, both kernel dimensions and HBM contention break.
For calibrated DeepEP calls, Tier~1 replaces only the main kernel while running the local router, layout step, and combine epilogue natively.

A grouped GEMM expects one contiguous token segment per local expert.
A token routed to two experts on one remote GPU produces two expert inputs but crosses the inter-node link once, so Tier~1 tracks expert assignments, destination ranks, and destination nodes separately.
It merges live router assignments with a warmup remote routing template to produce exact per-expert counts and offsets.
Skewed routing outside the calibrated regime escalates to Tier~2.
We fill remote payloads with bounded, non-zero BF16 values to avoid Hopper's clock boost on all-zero operands.

\begin{figure}[t]
  \centering
  \includegraphics[width=\columnwidth]{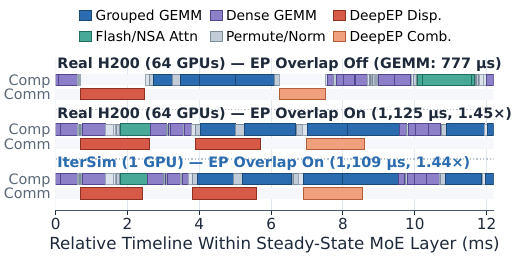}
  \caption{Nsight timelines on 64-GPU NSA-27B (EP=16) with overlap off (top), real overlap on (middle), and single-GPU \sys overlap on (bottom), reproducing the 2-wave GEMM slowdown.}
  \label{fig:intra_overlap}
\end{figure}

During service, the proxy reads outbound tokens, writes inbound tokens, and relays intra-node traffic through a buffer larger than L2 so transfers hit HBM alongside concurrent GEMMs (Figure~\ref{fig:intra_overlap}).
If contention stretches transfers past the service budget, they run to completion so physical bandwidth limits hold.

\subsection{Enforcing Stream Dependencies}
\label{sec:local_wait}

Overlap fidelity also depends on when a communication kernel starts moving data and unlocks consumers.
For DeepEP, modeled remote arrival gates the first payload operation, and release waits for both local memory work and the service budget.
Single-wave cooperative proxies synchronize at grid barriers before service and release, while multi-wave proxies use the shared time origin (\S\ref{sec:ov_intra}).
In native kernels, each CTA checks entry upon scheduling and releases consumers at its programmatic dependent launch (PDL) trigger or exit.

Preserving native CUDA events and PDL edges maintains dependency chains without source edits.
A delayed dispatch stalls its expert GEMM, while an independent shared-expert GEMM on another stream still runs and contends with waiting CTAs.
Deferred combine epilogues release both consumers and allocator buffers upon completion, and the same rule covers cross-step collectives like parameter all-gathers awaited in the next step.

\para{Arbitrating shared fabric ports}
Concurrent collectives also contend on shared physical links, such as DP or CP collectives sharing a ConnectX-7 NIC with cross-node DeepEP RDMA, concurrent streams saturating a PCIe root complex, or intra-node CP and EP groups sharing NVLink.
Modeling durations in isolation lets competing streams claim full bandwidth simultaneously.
We therefore place a device-side port arbiter on contended links, while uncontended links bypass arbitration queues.
The arbiter reserves transmit and receive time in slices of at most 5\,\us, balancing interleaving fidelity against atomic contention.
When arbitration delays a reservation, the extra wait extends the communication kernel's execution window so concurrent compute streams observe its prolonged occupancy.

\subsection{Intercepting Native Kernels (Tier~2)}
\label{sec:hj_sink}

When an agent edits a communication kernel's chunk size, tile schedule, or wait placement, the edit changes which chunks unpack or reduce while later transfers remain in flight.
A whole-kernel Tier-1 proxy cannot capture these intra-kernel effects without cluster re-profiling.
Although communication kernels and fused MegaKernels vary widely in scheduling, they issue remote transfers through a narrow set of device transport primitives---NVLink loads and stores, RDMA doorbells, and completion-flag polls.
Optimizations reshape control flow above these primitives rather than modifying the primitives themselves.
Tier~2 exploits this narrow interface by executing the edited packing, polling, and reduction loops on-GPU.
CUDA C++ kernels such as DeepEP compile against a single-header transport overlay, while DSL-generated MegaKernels such as Triton-distributed apply the same interception at these lowered primitives (\S\ref{sec:impl}).

On sends, the overlay redirects remote NVLink writes into a lane-indexed local shadow sink, keeping payload buffers at $O(1)$ across cluster widths (\S\ref{sec:impl}).
For RDMA sends, it reads local staging buffers to reproduce NIC DMA HBM traffic.
Device port clocks apply backpressure to redirected NVLink writes and charge outstanding RDMA work at each flush or wait.

On receives, warmup prepares synthetic payloads and a per-channel arrival schedule from our link model (\S\ref{sec:service}).
Each native poll advances the visible receive counter to bytes due at the current clock so completed chunks unpack while later chunks wait.
Warmup pre-population keeps synthetic copies off the timed stream, letting layout-preserving edits run under Tier~2 without a new timing table.
\section{Reconstructing Distributed Progress}
\label{sec:hijack}

One rank cannot observe two cluster quantities: remote transfer duration once peers are ready, and peer arrival time.
We factor distributed timing into two inputs.
Calibrated transport models supply each call's \emph{service budget} or link rate, while sampled step traces supply its \emph{arrival interval}.
This separation lets an agent move synchronization points or alter compute latency without invalidating transport measurements.

\subsection{Modeling Service Budgets from Link Calibration}
\label{sec:service}

For calibrated kernels, Tier~1 derives ready-peer service budgets covering only the code replaced by the proxy.
For DeepEP, this window spans the main kernel because pre-reduction and the epilogue still run natively.
For NCCL collectives, the budget covers the full collective including local copies.
Any delay from a late peer adds wait time before service starts (\S\ref{sec:local_wait}).

Accurate budgeting maps byte counts to the exact physical links traversed.
In hierarchical MoE dispatch, a token routed to two experts on one remote node crosses RDMA once and fans out over remote NVLink.
\sys queries each link's curve with these per-hop counts and interpolates between measured communication SM allocations.

Larger clusters do not need new multi-node tables at the target width.
We calibrate single-node NVLink curves and single-link RDMA parameters once at small scale, then compose them with the cluster fabric.
Across leaf-spine pods, the link model captures switch hops, spine oversubscription, ECMP contention, and endpoint-queue serialization.

This link model drives both tiers, yielding unmeasured-width budgets for Tier~1 and per-channel receive schedules for Tier~2 (\S\ref{sec:hj_sink}).
For two-hop MoE transfers, it routes batches across RDMA to a relay GPU and onward over NVLink, reversing for combine and projecting hot-rank fan-in under skew.
Each batch completion advances that channel's receive schedule at the chunk boundaries polled by native kernels.
To simulate thousands of GPUs in milliseconds, we keep the target NVLink domain and boundary ranks explicit while collapsing repeated symmetric pods into population-weighted groups.

\subsection{Replaying Correlated Peer Arrivals}
\label{sec:hj_rqmc}

\begin{figure}[t]
  \centering
  \includegraphics[width=\columnwidth]{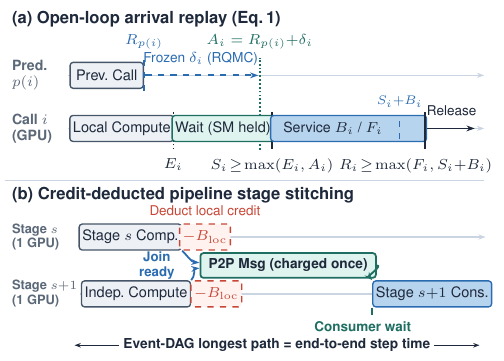}
  \caption{Distributed timing reconstruction: (a)~open-loop arrival replay anchored at predecessor release $R_{p(i)}$; (b)~credit-deducted pipeline stitching.}
  \label{fig:dist_replay}
\end{figure}

At any collective join, the slowest rank sets when service starts.
Lag at an expert-parallel join carries into the next data-parallel reduction and couples stalls across dimensions, which independent per-call wait models miss under skew.

We preserve cross-layer and cross-group dependence by sampling $k$ logical ranks over whole steady-state steps ($k \le 10$ in evaluation), switching logical rank metadata and routing permutations in-place within one warmed GPU process to avoid repeated startup or kernel-JIT warmup.
Each trace records local service times, inter-call compute intervals, and stream dependencies.
An offline CPU solver first checks a fast Gaussian arrival estimate against our heavy-tail guard (\S\ref{sec:credibility_boundaries}).
When skew triggers the guard, it draws virtual-rank trace assignments from the $k$-rank pool using eight Owen scrambles of 64 Sobol points~\cite{owen1997scrambled} and propagates release times across EP and DP joins (\S\ref{sec:eval_ablation}).

Replay also guards against feedback drift: if one pass feeds perturbed timestamps back into the next, residuals can oscillate across steps.
We freeze each sampled arrival interval $\delta_i$ before replay and anchor it to its causal predecessor in the live run.
Even if an intervening microbatch call delays local entry into a combine, its remote interval still starts at the actual release of its stream- or event-ordered predecessor.

Let $E_i$ be local entry time for call $i$, $R_{p(i)}$ its predecessor's actual release, and $\delta_i$ the frozen interval to peer readiness.
As shown in Figure~\ref{fig:dist_replay}a, target arrival $A_i$, service start $S_i$, and release $R_i$ obey
\begin{align}
 A_i &= R_{p(i)}+\delta_i, &
 S_i &\geq \max(E_i,A_i), \nonumber\\
 R_i &\geq \max(F_i,S_i+B_i), \label{eq:arrival_release}
\end{align}
where $F_i$ is local payload completion and $B_i$ is the Tier-1 budget.
Inequalities hold because CTA scheduling and port arbitration can extend execution past these bounds.
Early ranks wait until $A_i$, late ranks incur zero extra wait, and memory contention pushing $F_i$ past $S_i + B_i$ still finishes before release.
Under Tier~2, $A_i$ anchors each channel's receive schedule (\S\ref{sec:hj_sink}) instead of a single $B_i$.
Initial calls without a same-domain predecessor and ordinary collectives measure residual wait directly from $E_i$.

\subsection{Composing Pipeline Stages}
\label{sec:ov_pp}

Static bubble formulas double-count overlapped point-to-point (P2P) transfers on interleaved schedules such as VPP=2.
We instead run each distinct pipeline stage sequentially on one GPU, logging P2P sends and receives alongside compute-stream consumer wait sites (Figure~\ref{fig:dist_replay}b).
Consumer wait sites matter because a late transfer stalls a stage only after independent compute exhausts its overlap window.

An offline solver matches endpoints by group, source, destination, sequence, and tensor metadata.
Because both stages already paid a local transfer budget during replay, the solver deducts that credit from each endpoint's completion and takes the later of this deducted time and input readiness.
It joins sender and receiver at one FIFO-ordered message node charged once.
A longest-path traversal over the event DAG yields step time and per-stage wait, holding local compute intervals fixed so secondary shifts from stage retiming lie outside its scope.
\section{Adaptive Reuse Across Code Edits}
\label{sec:credibility}

An autonomous tuning loop tests dozens of edits across compute kernels, schedules, and communication code.
Re-profiling on a cluster after each edit destroys single-GPU speed, yet reusing stale profiles misleads search.
We organize offline measurements into a two-granularity hierarchy.
Coarse kernel profiles (Tier~1) capture vendor microarchitecture with tight error bounds, but fail silently when an edit changes communication internals or pushes routing into heavy skew.
Fine link parameters (Tier~2) depend only on physical NVLink and RDMA links, so they survive kernel rewrites without prior whole-kernel error bounds.

Because neither granularity suffices alone, a credibility gate governs each edit's lifecycle.
Before execution, it picks the coarsest still-valid granularity (Table~\ref{tab:cred_contract}).
After execution, it bounds step-time uncertainty to guide search and trigger targeted profiling only when needed.

\begin{table}[t]
\centering
\scriptsize
\setlength{\tabcolsep}{3.4pt}
\renewcommand{\arraystretch}{0.95}
\caption{Measurement reuse and execution path selection across edits.}
\label{tab:cred_contract}
\begin{tabularx}{\columnwidth}{@{}>{\raggedright\arraybackslash}p{2.05cm}>{\raggedright\arraybackslash}X>{\raggedright\arraybackslash}X>{\raggedright\arraybackslash}X@{}}
\toprule
\textbf{Edit Type} & \textbf{Reused Data} & \textbf{Execution Path} & \textbf{Extra Profiling} \\
\midrule
Compute, optimizer, schedule & Kernel and link curves & Tier~1 (proxy) & None \\
\addlinespace[1.5pt]
New scale, skewed MoE & Small-scale link curves & Tier~1 link or Tier~2 & $k$-rank GPU trace \\
\addlinespace[1.5pt]
Edited comm.\ kernel, MegaKernel & Calibrated link params & Tier~2 (native) & Validate winner \\
\addlinespace[1.5pt]
Uncalibrated link, sub-noise & --- & Fail closed or flag & Targeted calib.\ or cluster run \\
\bottomrule
\end{tabularx}
\end{table}

\subsection{Selecting Granularity Before Execution}
\label{sec:profile_reuse}
\label{sec:cred_envelope}

Profile caches keyed on tensor shapes alone fail silently under code evolution.
Changing a grouped-GEMM tile leaves DeepEP's curve valid, whereas editing DeepEP's chunk size keeps shapes identical yet invalidates its whole-kernel profile.
Each Tier-1 entry instead keys on kernel and host binary hashes, planner version, topology, placement, data type, layout, and SM allocation.

When an edit touches only compute kernels, optimizer code, or overlap schedules, communication keys match and Tier~1 runs with zero re-profiling.
Unmeasured SM counts interpolate within calibrated bounds, and larger widths query the small-scale link model (\S\ref{sec:service}).
The gate tags interpolated and scaled entries as extrapolation so their residual errors enter the uncertainty bound.

When an edit modifies a communication kernel, adds a fused MegaKernel, or drives MoE routing outside the calibrated regime, the gate escalates to Tier~2.
Tier~2 reuses calibrated link parameters on one GPU with zero cluster re-profiling (\S\ref{sec:hj_sink}).
Compile-time checks reject unhooked remote memory instructions or register spilling, and post-run checks verify remote byte counts and causal timestamp order.
If link parameters are uncalibrated or any check fails, the gate fails closed instead of returning biased numbers.

\subsection{Quantifying Uncertainty for Search Feedback}
\label{sec:credibility_boundaries}
\label{sec:paired_decision}

\para{Bounding step-time error}
For a calibrated Tier-1 run, regression residuals bound message-size curves, leave-one-out residuals bound SM interpolation, and held-out small-scale errors bound link-model scaling.
On a stream dependency graph, serial durations add and joins wait for the latest predecessor, so call errors can accumulate serially or switch the critical branch.
We sum duration-weighted service errors ($\rho_{\rm EP}$ for MoE and $\rho_{\rm NCCL}$ for NCCL and P2P) with arrival uncertainty $\Delta_{\rm wait}$ and steady-state variability $\Delta_{\rm meas}$ into a conservative half-width:
\begin{equation}
 \Delta_{\rm step} =
 T_{\rm EP}\rho_{\rm EP}+T_{\rm NCCL}\rho_{\rm NCCL}
 +\Delta_{\rm wait}+\Delta_{\rm meas},
 \label{eq:step_width}
\end{equation}
where $T_{\rm EP}$ and $T_{\rm NCCL}$ are budgeted MoE and NCCL service times.
Because Equation~\ref{eq:step_width} does not assume independent call errors, it holds under correlated contention.

Peer arrival estimation (\S\ref{sec:hj_rqmc}) follows the same fast-path and fallback rule.
We check the fast Gaussian estimate against a distribution-free heavy-tail guard computed from sampled rank means and pairwise difference variances.
When skew violates that guard, \sys falls back to $8 \times 64$ RQMC tail sampling to tighten $\Delta_{\rm wait}$, with degrees of freedom bounded by independent GPU rank traces.

\para{Guiding search with targeted profiling}
Small timing shifts can fall inside noise, as with the $+0.15\%$ EP=16 overlap gain in \S\ref{sec:bg_overlap}.
We compare baseline and candidate intervals $[L_A, U_A]$ and $[L_B, U_B]$ directly, reporting a speedup only when $U_B < L_A$, a slowdown when $L_B > U_A$, and flagging overlaps as unresolved.
Under Tier~2, whole-kernel error has no prior bound.
\sys therefore ranks inner-loop candidates by link-annotated single-GPU estimates and flags the winning candidate for targeted cluster validation before promotion.
Finally, the dominant term in Equation~\ref{eq:step_width} identifies the cheapest refinement: more rank traces for $\Delta_{\rm wait}$, extra steady-state steps for $\Delta_{\rm meas}$, or one calibration point for $\rho$.
Residual single-GPU observability limits are discussed in \S\ref{sec:discussion}.
\section{Implementation}
\label{sec:impl}

We implement \sys in about 9.7K lines of C++17 and CUDA (including PTX headers) plus 29K lines of Python without modifying Megatron-LM~\cite{narayanan2021megatron}, TorchTitan~\cite{liang2024torchtitan}, PyTorch, NCCL, DeepEP~\cite{zhao2025deepep}, or open-source MegaKernels.
The native layer provides the NCCL shim, planner adapter, CUDA-event tracker, port arbiter, and Tier-1/Tier-2 kernels, while Python handles two-wave orchestration, calibration catalogs, the credibility gate, and arrival/pipeline solvers. We used coding agents to assist with implementation and testing, while designing the architecture and validating all components against physical clusters ourselves.

\para{Library interposition}
After a CUDA-free child locks a SHA-256 5D-placement digest, the launcher re-executes via \texttt{execve} with \texttt{LD\_PRELOAD} before PyTorch binds shared symbols and attaches lightweight Python hooks.
The preload shim intercepts NCCL and profiling-alias symbols and synthesizes communicator IDs in a local key-value store, preserving unmodified single-rank \texttt{ProcessGroupNCCL} and \texttt{recordStream} lifetimes.
A hidden-visibility planner library (compiled for Hopper and Ampere) invokes NCCL's topology planner without symbol clashes, while \texttt{dlsym} hooks on \texttt{cuModuleGetFunction} and \texttt{cuLaunchKernelEx} append Tier-1/Tier-2 context arguments to DeepEP JIT kernels without recompiling wheels.

\para{Hot-path GPU pacing}
Timed steps avoid host synchronization and extra CUDA events.
Kernels pace with \texttt{\%globaltimer} and 32--512\,ns \texttt{\_\_nanosleep} loops, log timestamps to device slots copied back after timed windows, and defer PDL completion until after budget synchronization.
A 16-stream stack-inlined vector clock tracks over $10^5$ event calls per step, while cache-line-isolated \texttt{atomicCAS} clocks serialize shared fabric and PCIe airtime.

\para{Single-shard memory isolation}
Device memory stays within one shard via weak-referenced optimizer gathers and masked 64\,MiB send/receive shadow pools ($\approx$97\,MiB at EP=1,024), with incompressible 128\,MiB TMA rings exceeding H200's 50\,MiB L2 cache to preserve DRAM pressure.
Non-zero BF16 buffer seeding (\S\ref{sec:proxy}) and post-warmup allocator retry vetoes (\S\ref{sec:discussion}) guard timing and HBM fidelity.

\para{Multi-stack execution}
Thin adapters connect \sys to TorchTitan (3.4K lines for pre-multiplied reductions and 32-channel \texttt{all\_to\_all\_single} gates) and to Triton-distributed~\cite{zheng2025tritondistributed} and FLUX~\cite{flux} MegaKernels (4.9K lines).
Before dispatching two-wave workers, a BF16 GEMM probe ($\ge 725$\,TFLOP/s) checks GPU health, and offline NumPy solvers run outside the timed window.
\section{Evaluation}
\label{sec:eval}

\setlength{\textfloatsep}{6pt plus 2pt minus 2pt}
\setlength{\dbltextfloatsep}{6pt plus 2pt minus 2pt}
\setlength{\floatsep}{6pt plus 2pt minus 2pt}
\setlength{\dblfloatsep}{6pt plus 2pt minus 2pt}

\begin{figure*}[t]
  \centering
  \includegraphics[width=\textwidth]{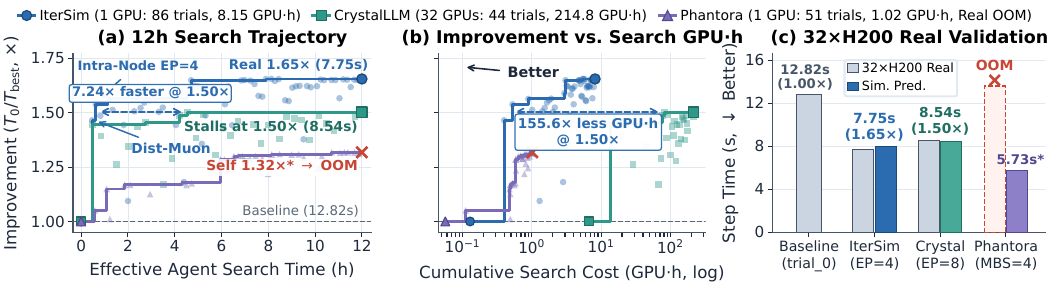}
  \caption{12-hour agent tuning on 32-GPU Qwen3-30B-A3B: (a)~search trajectory; (b)~improvement vs.\ cumulative \gpuhr ($\nwarrow$ Better); (c)~blind 32-GPU validation.}
  \label{fig:rsi_search}
\end{figure*}

We evaluate \sys to answer five questions:
\begin{itemize}[leftmargin=1.2em,itemsep=0.5pt,topsep=1.5pt]
  \item How much does \sys accelerate agent tuning and cut GPU cost? (\S\ref{sec:eval_rsi})
  \item How accurately and cheaply does \sys scale up to 256 GPUs on one GPU? (\S\ref{sec:eval_e2e})
  \item Can \sys predict whether overlap and skew speed up or slow down training? (\S\ref{sec:eval_overlap})
  \item Does accuracy hold across custom kernels, frameworks, and hardware? (\S\ref{sec:eval_generality})
  \item How much does each design component contribute? (\S\ref{sec:eval_ablation})
\end{itemize}

\subsection{Experimental Setup}
\label{sec:eval_setup}

\para{Testbeds}
Our primary cluster has 32 nodes with 256 NVIDIA H200 GPUs (eight 141\,GiB HBM3e GPUs per node over 450\,GB/s NVSwitch and eight 50\,GB/s ConnectX-7 NICs), plus a dual-NUMA server with eight A100-80GB PCIe Gen4 GPUs without NVLink.
Primary workloads run unmodified Megatron-LM~\cite{narayanan2021megatron} on PyTorch~\cite{ansel2024pytorch2} with NCCL and DeepEP~\cite{zhao2025deepep} in BF16 (FP32 reductions, sequence length 4,096).
Generality tests add TorchTitan 0.2.1~\cite{liang2024torchtitan} and six open-source Hopper MegaKernel families from Triton-distributed~\cite{zheng2025tritondistributed}, FLUX~\cite{flux}, TileLink~\cite{tilelink}, and COMET~\cite{comet}.

\para{Workloads}
Agent tuning optimizes 128-expert Qwen3-30B-A3B~\cite{yang2025qwen3} on 32 H200 GPUs under unforced WikiText-103~\cite{merity2017wikitext} routing.
Our scaling benchmark spans 35 H200 configs across 32--256 GPUs from NSA-27B-A3B~\cite{yuan2025nsa}, Qwen3-235B-A22B, and dense Qwen3-32B, covering 13 overlap-toggle pairs (DP, EP, interleaved VPP) and three skewed MoE probes.
Smaller-scale tests add 8--16 GPU TorchTitan runs and 8-GPU A100 PCIe runs of NSA-27B-A3B and Qwen3-8B.

\para{Baselines}
We compare \sys against real cluster runs and two execution-based simulators: multi-GPU CrystalLLM~\cite{xi2026crystalllm} and host-stub Phantora~\cite{qin2026phantora}.
Analytical and trace-based tools such as SimAI~\cite{wang2025simai}, ASTRA-sim~\cite{won2023astrasim2,astrasim3_2026}, and Charon~\cite{charon2026} assume pre-collected profiles and do not directly capture code edits.

Steady-state step time is the median of profiler-free steps 6--28 after five warmups, with memory snapshots and Nsight traces run separately.
Cost counts active GPU-hours (excluding Phantora's CPU time), and one-time calibration at $W \le 32$ takes 1.42\,\gpuhr on H200 and 0.53\,\gpuhr on A100 without re-calibration at larger scales.

\subsection{End-to-End Agent Tuning}
\label{sec:eval_rsi}

We first test whether \sys lets an autonomous coding agent find faster real-cluster setups under a fixed wall-clock budget.
Unforced WikiText-103 routing on 128-expert MoE makes search hard because skewed loads couple parallelism, recomputation, optimizer sharding, CUDA Graph fusion, and DeepEP layout against H200's 141\,GiB HBM ceiling.

\para{Tuning task}
An identical Codex agent adapted from ATTUNE~\cite{fan2026attune} runs for 12 wall-clock hours on the 32-GPU Qwen3-30B-A3B task (global batch size 1,024) starting from EP=8, DP=32, micro-batch size 1, and replicated Muon~\cite{liu2025muon}.
The agent optimizes distributed schedules and kernel execution, switching attention, router, and fused Newton--Schulz kernels while tuning grouped-GEMM tile alignment, DeepEP SM quotas, pre-reduction layouts, and submodule CUDA Graphs under locked batch-size and update-equivalence invariants.
We evaluate custom \texttt{.cuh} kernel mutations and fused MegaKernels separately in \S\ref{sec:eval_generality} to isolate simulator quality from LLM code-generation variance.
Each simulator acts as the sole search evaluator, and each run's winner gets one blind 32-GPU cluster validation.

\para{Tuning outcome}
Figure~\ref{fig:rsi_search} shows that \sys beats both baselines in real-cluster speedup and search efficiency.
The \sys-guided agent reaches 1.65$\times$ real speedup at 389.2\,TFLOP/s per GPU, matching \sys's 7.96\,s prediction within $+2.7\%$.
It hits CrystalLLM's peak 1.50$\times$ target 7.24$\times$ faster in wall-clock time at 155.6$\times$ fewer GPU-hours, and finishes 10.2\% faster over 12 hours using 16--32$\times$ fewer GPUs and 26.4$\times$ fewer total GPU-hours.
In contrast, Phantora's predicted winner crashes with \texttt{CUDA OOM} on Step~1 backward.

\para{Why \sys wins}
Fast single-GPU turnaround nearly doubles trial throughput over CrystalLLM (Figure~\ref{fig:rsi_search}a) while preserving hardware fidelity.
After sharding replicated Muon states with fused Newton--Schulz CUDA Graphs, the \sys agent tests micro-batch size 4 setups, which \sys flags as OOM by projecting roughly 10\,GiB of 32-rank \texttt{NCCL\_CUMEM} and NVSHMEM buffers.
Avoiding that memory cliff, the agent moves to intra-node EP=4 at micro-batch size 2 without recomputation.
This layout with DeepEP's expanded buffers over NVSwitch cuts straggler wait from 1.46\,s to 0.73\,s and leaves 20\,GiB of real HBM headroom.

Both baselines fail on opposite sides of the fidelity--speed trade-off.
CrystalLLM predicts accurately, but multi-GPU replay halves trial throughput so its agent runs out of time before escaping EP=8.
Phantora under-predicts the baseline at 7.55\,s and omits 32-rank buffers and expert skew, causing its agent to discard real EP overlap wins and pick a micro-batch size 4 setup estimated at 126.7\,GiB that OOMs on hardware.

\begin{table*}[t]
\centering
\footnotesize
\setlength{\tabcolsep}{2.4pt}
\renewcommand{\arraystretch}{0.95}
\caption{Cost, 1-GPU serial turnaround, and accuracy across 35 H200 configs spanning 32--256 GPUs, 13 overlap pairs, and three skewed MoE probes. \sys runs both in-process $k$-rank sampling and stage-by-stage replay serially on one physical GPU ($11.09$\,\gpuhr total; $12.51$\,\gpuhr including one-time calibration), averaging $20.0$\,m per config ($13.9$\,m median).}
\label{tab:e2e}
\begin{tabular}{@{}lcccc@{}}
\toprule
\textbf{Metric (35 H200 Configs)} & \textbf{Real} & \textbf{\sys (Ours)} & \textbf{CrystalLLM~\cite{xi2026crystalllm}} & \textbf{Phantora~\cite{qin2026phantora}} \\
\midrule
Physical GPUs per Run & 32--256 GPUs & \cellcolor{rowtint}\textbf{1 GPU ($O(1)$)} & 16--128 ($2\max(\text{TP},\text{EP})$) & 1 GPU (profiling) \\
Total Cost (vs.\ Real) & 821.2\,\gpuhr (1.0$\times$) & \cellcolor{rowtint}\textbf{11.09\,\gpuhr (74.1$\times$ less)} & 1,398.5\,\gpuhr (1.7$\times$ Real) & 0.01\,\gpuhr (CPU DES) \\
Per-Config Turnaround & 8--26\,m & \cellcolor{rowtint}\textbf{20.0\,m (13.9\,m med., 1 GPU)} & 27--181\,m (3.3$\times$ slower) & 5--1,021\,m (4.84\,h avg, TO) \\
\midrule
Completed / Within 5\% Error & 35/35 (Ground Truth) & \cellcolor{rowtint}\textbf{35/35 / 35/35 (100\%)} & 35/35 / 35/35 (100\%) & 14/35 / 4/35 (7 unsup.) \\
Mean Step Accuracy (Bal./Skew) & 100\% & \cellcolor{rowtint}\textbf{98.3\% (98.4\% / 96.7\%)} & 99.3\% (99.5\% / 97.5\%) & 85.2\% (85.2\% / Unsup.) \\
Peak HBM Accuracy (Max Err) & 21.8--111.7\,GiB & \cellcolor{rowtint}\textbf{99.3\% (Max 1.93\%)} & 99.99\% (16--128 GPUs) & 98.9\% (Max 1.90\%, 14/35 Bal.) \\
Overlap Signs / Gain MAE & 6 DP, 4 EP, 3 VPP & \cellcolor{rowtint}\textbf{13/13 (100\%) / 0.48\,\pp} & 13/13 (100\%) / 0.67\,\pp & 3/5 (2 flips) / 5.17\,\pp \\
\bottomrule
\end{tabular}
\end{table*}

\begin{figure}[!b]
  \centering
  \includegraphics[width=\columnwidth]{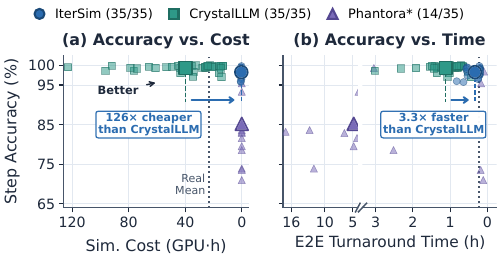}
  \caption{Step-time accuracy vs.\ cost and turnaround across 35 H200 configs ($\nearrow$ Better). \sys matches CrystalLLM at 126$\times$ lower cost.}
  \label{fig:pareto}
\end{figure}

\subsection{Accuracy vs.\ Evaluation Cost}
\label{sec:eval_e2e}
\label{sec:eval_efficiency}
\label{sec:eval_scale}

\begin{figure*}[t]
  \centering
  \includegraphics[width=\textwidth]{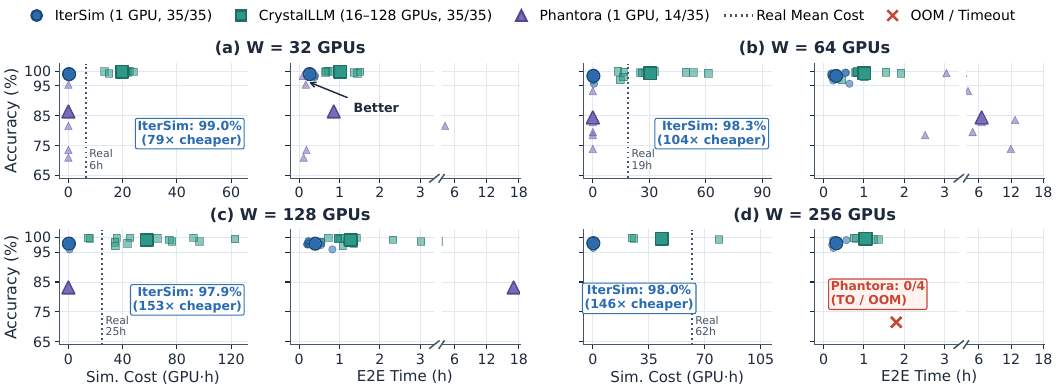}
  \caption{Step-time accuracy vs.\ per-config GPU cost (left) and turnaround (right) across 32--256 H200 GPUs ($\nwarrow$ Better; solid = scale means; dotted = real mean cost).}
  \label{fig:scale_steptime}
\end{figure*}

To explain why \sys wins the tuning loop, we evaluate all three simulators across 35 H200 configs from 32 to 256 GPUs (Table~\ref{tab:e2e} and Figure~\ref{fig:pareto}).

\para{35-config comparison}
Only \sys reaches Figure~\ref{fig:pareto}'s upper-right Pareto corner, matching multi-GPU CrystalLLM's accuracy (98.3\%) at 126.1$\times$ lower GPU cost and 3.3$\times$ faster turnaround on a single GPU.
Running both in-process rank sampling and stage-by-stage replay serially on one physical H200 totals 11.09\,\gpuhr across all 35 configs (74.1$\times$ below real clusters, or 65.6$\times$ including one-time 1.42\,\gpuhr calibration), averaging 20.0\,m per config (13.9\,m median) versus CrystalLLM's 66.9\,m on 16--128 GPUs (1.7$\times$ real cost).
Phantora avoids GPU cost, but its multi-process CPU simulation runs 14.5$\times$ slower while losing accuracy and completion.

\para{Scaling from 32 to 256 GPUs}
Across an 8$\times$ scale-out (Figure~\ref{fig:scale_steptime}), \sys holds high accuracy at a nearly flat cost of 0.25--0.38\,\gpuhr per config.
Under weak scaling on rail-optimized Clos fabrics, per-rank shapes stay fixed so SM wave quantization, HBM contention, and PDL overlap remain local to one GPU.
Cluster width enters only through fabric hop depth and the $O(\sqrt{\log G})$ straggler tail (\S\ref{sec:hj_rqmc}), while open-loop replay prevents drift and the credibility gate escalates unseen 8-node EP=64 runs to Tier~2.

Both baselines hit $O(W)$ scaling walls.
CrystalLLM keeps coupled TP and EP groups physically live, reaching up to 577$\times$ \sys's cost at $\text{EP}=W/2$ (153$\times$ on average at $W=128$) and requiring $2W$ GPUs for full-width EP.
Phantora forks $W$ CPU rank processes, exceeding host RAM limits and timing out at $W \ge 128$.
\sys instead folds shadow buffers to $O(1)$ size and collapses symmetric pods during network simulation, decoupling evaluation cost from cluster width.

\subsection{Hardware Contention Fidelity}
\label{sec:eval_overlap}

\begin{figure}[!b]
  \centering
  \includegraphics[width=\columnwidth]{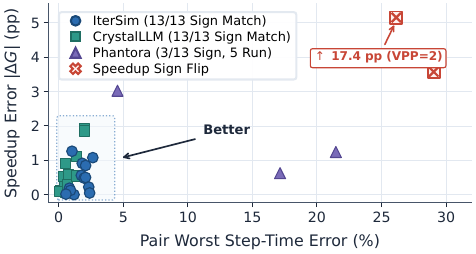}
  \caption{Worst-arm step error vs.\ speedup error $|\Delta G|$ across 13 H200 overlap pairs ($\swarrow$ Better). \sys stays within 2.65\% step error and 1.27\,\pp $|\Delta G|$.}
  \label{fig:joint_overlap}
\end{figure}

\begin{figure*}[t]
  \centering
  \includegraphics[width=\textwidth]{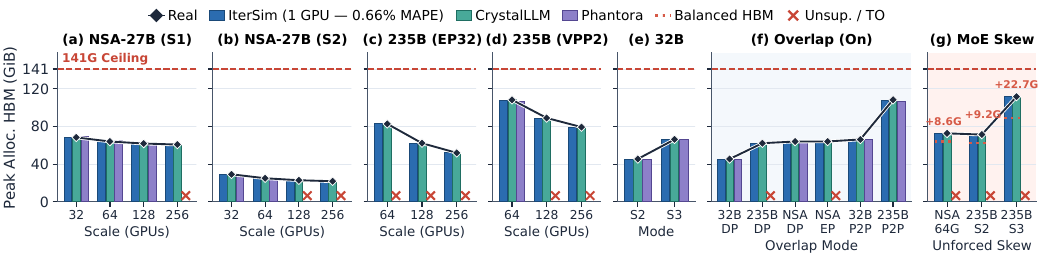}
  \caption{Peak allocated HBM across five baseline families ($W=32\text{--}256$) and three skewed MoE probes below 141\,GiB. \sys reaches 99.3\% accuracy (0.66\% MAPE).}
  \label{fig:peak_mem}
\end{figure*}

\para{Overlap sign and SM contention}
Across 13 H200 overlap pairs (Figure~\ref{fig:joint_overlap}), \sys matches multi-GPU CrystalLLM on every overlap sign at 0.48\,\pp gain MAE (0.65 vs.\ Phantora's 5.17\,\pp, 7.9$\times$ lower across Phantora's five completed pairs) with zero sign inversions.
Phantora flips two signs on its five completed pairs, predicting a $-12.68\%$ slowdown on VPP=2 where real training speeds up by $+4.69\%$.
This gap confirms why relative speedup $G$ alone misleads: uniform bias cancels within one topology, then breaks once contention shifts across modes.

Nsight traces on 64-GPU NSA-27B EP=16 explain the hardware root cause.
DeepEP's 24 communication CTAs reserve 227 of 228\,KiB of per-SM shared memory, leaving 108 of 132 SMs for persistent 132-CTA grouped GEMMs.
Single-wave GEMMs split into two waves and contend for HBM3e bandwidth, stretching execution by 1.45$\times$.
Cross-node RDMA also shares ConnectX-7 NICs with DP collectives (\S\ref{sec:local_wait}).
On one GPU, \sys reproduces a 1.44$\times$ GEMM slowdown at 126$\times$ lower GPU cost than CrystalLLM (0.20 vs.\ 25.3\,\gpuhr), while Phantora misses on-chip contention (1.00$\times$).

\begin{figure*}[t]
  \centering
  \includegraphics[width=\textwidth]{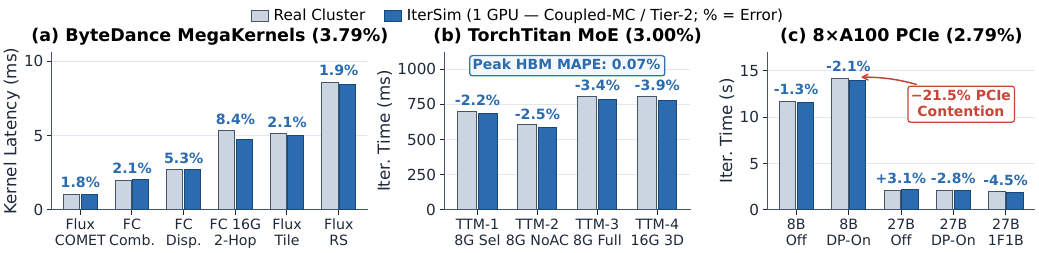}
  \caption{Generality on one GPU: (a)~six Hopper MegaKernel families (33 cases, 8--16 H200); (b)~TorchTitan MoE (8--16 H200); (c)~8-GPU A100 PCIe.}
  \label{fig:cross_arch}
\end{figure*}

\para{Peak HBM under skew}
Accurate HBM prediction prevents agents from selecting OOM setups like Phantora's winner in \S\ref{sec:eval_rsi}.
In Figure~\ref{fig:peak_mem}, \sys matches multi-GPU CrystalLLM on one GPU (0.66\% overall MAPE vs.\ Phantora's 1.11\% on its 14 completed balanced runs) and reaches 99.8\% accuracy on the three skewed MoE probes near 141\,GiB where Phantora fails to run.
Hot-expert skew stretches steps by 1.75--1.85$\times$ and creates overlapping transient activations that break Phantora's estimator.
\sys runs unmodified PyTorch with \texttt{recordStream} tracking, weak-referenced DDP shards, and Tier-2 router projection to preserve real allocator watermarks and hold skewed step accuracy at 96.7\%.

\subsection{Cross-Stack Generality}
\label{sec:eval_generality}

\begin{figure*}[t]
  \centering
  \includegraphics[width=\textwidth]{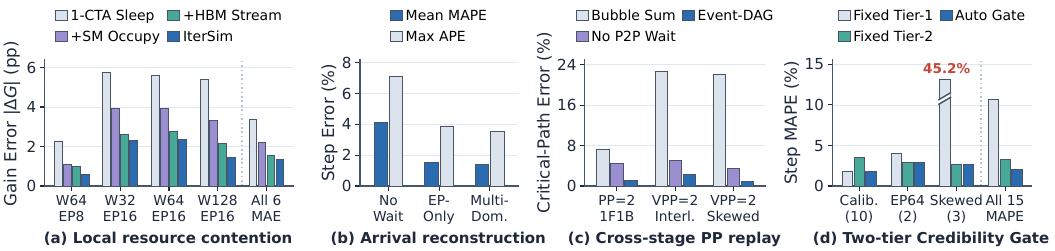}
  \caption{Component ablations on H200: (a)~local contention; (b)~arrival sampling; (c)~pipeline event-DAG replay; (d)~two-tier gate dispatch.}
  \label{fig:eval_resource_ablation}
  \label{fig:eval_reconstruction_ablation}
  \label{fig:eval_credibility_ablation}
\end{figure*}

Figure~\ref{fig:cross_arch} shows that \sys generalizes beyond Megatron-LM and NVSwitch H200 without recalibration or source edits.

\para{Custom CUDA kernels}
While \S\ref{sec:eval_rsi} evaluates closed-loop tuning across schedules and kernel execution parameters, coding agents also rewrite communication kernel internals and adopt fused device-initiated operators.
Hopper MegaKernels embed TMA writes and \texttt{ncclGin} RDMA inside persistent WGMMA loops without host collective boundaries, which neither host-stub Phantora nor host-\texttt{c10d}/NCCL CrystalLLM can emulate on one GPU.
Intercepting device transport primitives directly in Tier~2 lets \sys evaluate 135 mutated DeepEP \texttt{.cuh} runs at 6.92\% error, 7.5$\times$ lower than static profiles (52.2\%).
Across the 33 open-source MegaKernel cases up to 16 H200 GPUs and 55\% skew (Figure~\ref{fig:cross_arch}a), Tier~2 reaches 96.2\% accuracy at 25.0$\times$ lower GPU cost.
Under 55\% skew, hot-rank execution against our shadow sink replays overloaded tile waves on silicon, leaving an 8.4\% residual on skewed 16-GPU 2-hop GIN from unmodeled multi-QP RNIC doorbell coalescing.

\para{TorchTitan MoE}
Intercepting below PyTorch's collective ABI transfers cleanly to TorchTitan 0.2.1 running 3D FSDP2+EFSDP+EP MoE on Qwen3-30B-A3B at 8--16$\times$ fewer GPUs (Figure~\ref{fig:cross_arch}b).

\para{Non-NVLink A100 PCIe}
On the 8-GPU A100 PCIe server without NVLink (Figure~\ref{fig:cross_arch}c), cross-NUMA AllReduce and intra-NUMA TP saturate the PCIe root complex and turn DP overlap into a $-21.5\%$ slowdown.
\sys matches all three overlap signs and 100\% HBM accuracy on one GPU, and its port arbiter predicts $-20.5\%$ to avoid the 24.6\,\pp sign-flipping error of un-arbitrated simulation ($+3.1\%$).

\subsection{Ablation Studies}
\label{sec:eval_ablation}
\label{sec:eval_resource_ablation}
\label{sec:eval_reconstruction_ablation}
\label{sec:eval_credibility_ablation}

Figure~\ref{fig:eval_resource_ablation} confirms that all three mechanisms are required for high fidelity on H200.

\para{Local contention proxy}
Across 15 balanced NSA-27B runs (Figure~\ref{fig:eval_resource_ablation}a), a zero-occupancy sleep proxy leaves SMs and HBM idle, incurring 3.36\,\pp gain MAE and over-predicting EP overlap by over 5.4\,\pp.
Restoring 24-CTA shared-memory occupancy, L2-bypassing DRAM streaming, PDL, and port arbitration cuts gain MAE by 2.5$\times$ to 1.34\,\pp.

\para{Distributed timing reconstruction}
Holding the local proxy fixed across 15 balanced runs (Figure~\ref{fig:eval_resource_ablation}b), omitting peer wait incurs 4.13\% step MAPE (7.09\% max), whereas multi-domain $8 \times 64$ RQMC arrival replay cuts it to 1.42\% (3.53\% max).
Adding the heavy-tail guard (\S\ref{sec:credibility_boundaries}) further cuts skewed step error from 41.2\% ($k=0$) and 25.7\% ($k=2$) to 4.0\% while resolving the remaining overlap sign flip (6/6 vs.\ 5/6).
Across 16 pipeline runs (Figure~\ref{fig:eval_resource_ablation}c), credit-deducted event-DAG replay (\S\ref{sec:ov_pp}) cuts overall error by 9.0$\times$ over naive bubble summation (1.45\% vs.\ 13.0\%), including 9.7$\times$ on balanced interleaved VPP=2 (2.33\% vs.\ 22.7\%) and 25.7$\times$ under skew (0.86\% vs.\ 22.1\%).

\para{Two-tier credibility gate}
Across 15 held-out runs (Figure~\ref{fig:eval_resource_ablation}d), Fixed Tier~1 beats Fixed Tier~2 in-envelope but collapses under skew.
Auto Gate keeps Tier~1 on certified runs and escalates out-of-envelope runs to Tier~2, reaching 97.9\% accuracy while flagging the sub-noise $+0.15\%$ EP=16 gain as indistinguishable.
\section{Discussion}
\label{sec:discussion}
\label{sec:eval_credibility}

\para{Single-GPU observability limits}
Executing one shard preserves compute scheduling and local memory behavior, while two cluster effects remain only partially observable on one device.
First, uncalibrated instruction-level request counting bypasses the NIC and misses intra-kernel queue-pair and doorbell contention on small chunks, causing up to 38.0\% single-kernel error.
We ground both tiers in calibrated link parameters and flag uncalibrated regimes via the credibility gate.
Second, near the 141\,GiB HBM ceiling on 40-layer EP=32, one GPU sees 25 local \texttt{cuMemCreate} reclaim retries ($+15.2\%$ slowdown).
Across 32 GPUs, collectives synchronize the slowest peer into 1,237 retries and a $-121.7\%$ collapse.
We therefore treat post-warmup allocator retries and memory redlines as hard admission vetoes.

\para{Role in agentic training stacks}
\sys predicts cluster step time and peak memory under the assumption that candidate edits preserve numerical equivalence.
It complements neighboring stack layers: coding agents propose kernels and schedules, equivalence verifiers check functional correctness~\cite{lu2025trainverify}, and runtime profilers or collective tracers diagnose production anomalies~\cite{huang2025neutrino,deng2025mycroft}.
\section{Related Work}
\label{sec:related}

\para{Distributed training simulators}
Offline simulators estimate training performance without running concurrent GPU workloads.
SimAI~\cite{wang2025simai} and ASTRA-sim~\cite{won2023astrasim2,astrasim3_2026} pair analytical compute models with network simulation, and Charon~\cite{charon2026} analyzes static graphs with hierarchical link sharing.
Other tools extrapolate operator profiles~\cite{isaev2023calculon,bang2024vtrain,duan2024proteus,lu2023distsim,gui2025multiverse,golden2025prism,yu2021habitat,feng2024echo}, replay traces~\cite{zhu2020daydream,hu2022dpro,sridharan2023chakra}, or model stragglers~\cite{lin2025stragglers}.
Because these models assume fixed kernels or static graphs, they miss how code edits alter GPU contention and allocator lifetimes.

Execution-based emulators run unmodified stacks to improve fidelity.
Phantora~\cite{qin2026phantora} executes Python frameworks over virtual-time host stubs and a network simulator, which misses intra-GPU contention and device-initiated RDMA while consuming 144--237\,GiB of host RAM.
CrystalLLM~\cite{xi2026crystalllm} extends selective emulation~\cite{liu2017crystalnet} by running target ranks on $2\max(\text{TP},\text{EP})$ sandbox GPUs and replaying sliced graphs for remaining peers, excluding custom device-initiated kernels.
We instead keep hardware fixed at one GPU and intercept device transport primitives without framework edits.

\para{LLM inference simulators}
Serving simulators such as Vidur~\cite{agrawal2024vidur} and Frontier~\cite{feng2025frontier}, along with chip-to-system models such as Uni$^3$Sim~\cite{yang2026uni3sim} and others~\cite{llmcompass,cho2024llmservingsim,bambhaniya2024genz}, model continuous batching and disaggregated KV-cache scheduling over profiled operator tables to optimize serving SLOs.
Distributed training is instead governed by multi-dimensional collective synchronization and concurrent backward-pass contention under evolving kernels.

\para{Low-level GPU and network simulation}
Cycle-level GPU simulators such as Accel-Sim~\cite{khairy2020accelsim} are too slow for full training steps, and compiler cost models predict single-kernel latency~\cite{chen2018tvm,zheng2020ansor} rather than multi-stream contention.
Network engines such as ns-3~\cite{riley2010ns3}, parallel CPU engines~\cite{gao2023dons,bai2024unison}, and GPU-based UltraSim~\cite{sit2026ultrasim} accelerate packet-level simulation for predetermined flows.
\sys avoids microarchitectural modeling by executing kernels on a physical GPU, and its link models complement faster packet-level backends.

\para{Coding agents for GPU optimization}
Modern training stacks rely on automated parallelization~\cite{zheng2022alpa,lin2024nnscaler} and fused overlap kernels~\cite{zhao2025deepep,flux,tilelink,comet,zheng2025tritondistributed}.
Coding agents such as AlphaEvolve~\cite{novikov2025alphaevolve}, KernelEvolve~\cite{kernelevolve}, A-Train~\cite{chen2026atrain}, and RL or multi-agent generators~\cite{wei2025astra,tschand2025swizzleperf,jaber2026autokernel,mai2026argus,baronio2026kevin,li2025cudal1} automate this loop.
Most kernel agents and benchmarks~\cite{ouyang2025kernelbench,li2025tritonbench,xing2026flashinferbench} evaluate isolated operators on one node, while end-to-end training agents pay high cluster costs.
\sys complements them with fast single-GPU feedback on cluster step time and peak memory.
\section{Conclusion}
\label{sec:conclusion}

We presented \sys, a single-GPU training simulator for agent tuning.
\sys runs compute and communication concurrently on one GPU to capture contention, reconstructs remote progress from traces and link models, and uses credibility checks to reuse profiles while escalating out-of-profile kernels.
In 12 hours on 32 H200 GPUs, \sys reaches a 1.65$\times$ real speedup versus 1.50$\times$ for CrystalLLM at 26.4$\times$ fewer GPU-hours, backed by 98.3\% step and 99.3\% HBM accuracy on 35 configs at 74.1$\times$ lower cost than clusters and 126.1$\times$ than CrystalLLM.

\end{document}